\documentclass[sigconf,nonacm]{acmart}

\usepackage{booktabs}
\usepackage{amsmath}

\usepackage{amssymb}
\usepackage{array}
\usepackage{placeins}
\usepackage{multirow}
\usepackage{xcolor}
\usepackage{tikz}
\usetikzlibrary{positioning,arrows.meta,shapes.geometric,fit,backgrounds}
\usepackage{pgfplots}
\usepgfplotslibrary{fillbetween,groupplots}
\pgfplotsset{compat=1.18}

\definecolor{navy}{RGB}{31,78,121}
\definecolor{slate}{RGB}{90,106,122}
\definecolor{amber}{RGB}{217,119,6}
\definecolor{crimson}{RGB}{185,28,28}
\definecolor{teal}{RGB}{15,118,110}
\definecolor{softgray}{RGB}{244,246,248}
\definecolor{softblue}{RGB}{235,243,250}
\definecolor{softamber}{RGB}{254,243,199}
\definecolor{softred}{RGB}{254,226,226}
\definecolor{softteal}{RGB}{204,251,241}

\begin{document}

\title{A Frozen Test Is Not Enough: Queue Assumptions, Volume Matching, and Placebo Tests in Market-Making Backtests}

\author{Anand Sisodiya}
\affiliation{%
  \institution{Georgia Institute of Technology}
  \city{Atlanta}
  \state{GA}
  \country{USA}}

\begin{abstract}
Pre-specifying an analysis limits researcher discretion but does not validate the execution simulator on which the analysis runs. We study this gap for passive market making on Binance USDT-margined perpetual futures, using five-level order-book snapshots and trade prints. In a frozen test on four assets, a quoting rule that skews and widens with depth imbalance outperformed a fill-matched vanilla quoter by $+0.108$ basis points (bps) per fill; a time-shifted placebo signal attained $+0.087$ of this. The simulator assumed no queue ahead of quotes placed behind the best price. When the full displayed depth is instead placed ahead of such quotes (a post-hoc analysis), the four-asset gain falls to $+0.029$ and is indistinguishable from the placebo. The finding is not uniform: pooled over 12 further assets, the rule still exceeds its placebo by $+0.017$ (95\% CI $[+0.009,+0.026]$), although only five of them do so individually. A fill-level decomposition indicates that queueing leaves the quoted distance advantage largely intact while worsening the subsequent price move. Two further frozen tests, of a tick-size explanation and of a learned quoter, failed. We argue that queue assumptions should be stated and swept as explicitly as any hyperparameter. No profitable strategy is claimed.
\end{abstract}

\maketitle

\section{Introduction}
A backtest of a passive strategy must decide when a resting order would have been filled. Historical order-book data do not answer this: they show the displayed depth at each price, not where a hypothetical order would have stood in the queue. The answer is therefore an assumption of the simulator. It matters because passive fills are adversely selected: an order is most likely to be filled when the price is about to move against it~\cite{delise2024,albers2025}. Models that treat fills as independent of subsequent price changes~\cite{avellaneda2008,cartea2015} do not capture this dependence.

Common safeguards, including walk-forward evaluation and pre-specified protocols, restrict how an analyst selects and interprets results. They do not test the simulator. We ask: \emph{can a quoting rule pass a pre-specified out-of-sample test largely because of an unexamined queue assumption?} In our data the answer is yes for one group of assets and only partly for another.

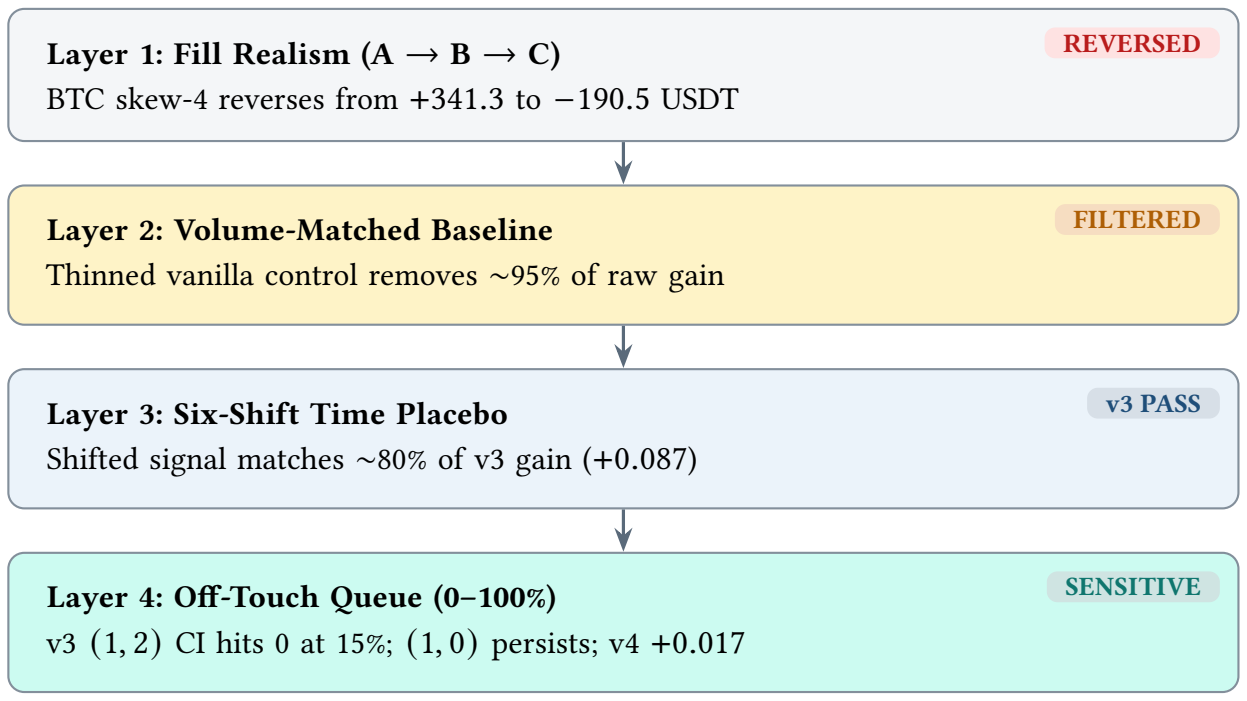
\begin{figure}[t]
\centering
\begin{tikzpicture}[
  node distance=0.28cm,
  card/.style={draw=slate!75, rounded corners=3pt, minimum width=0.96\columnwidth, text width=0.90\columnwidth, align=left, font=\scriptsize, inner sep=5pt, inner ysep=6pt},
  tag/.style={rounded corners=2pt, font=\tiny\bfseries, inner xsep=3.5pt, inner ysep=1.2pt, anchor=north east},
  arr/.style={-{Stealth[length=4.5pt]}, semithick, slate}
]
\node[card, fill=softgray] (l1) {\textbf{Layer 1: Fill Realism (A $\to$ B $\to$ C)}\\[1.5pt]BTC skew-4 reverses from $+341.3$ to $-190.5$ USDT};
\node[tag, fill=softred, text=crimson] at ([xshift=-3.5pt,yshift=-3.5pt]l1.north east) {REVERSED};

\node[card, fill=softamber, below=of l1] (l2) {\textbf{Layer 2: Volume-Matched Baseline}\\[1.5pt]Thinned vanilla control removes $\sim$95\% of raw gain};
\node[tag, fill=amber!25, text=amber!80!black] at ([xshift=-3.5pt,yshift=-3.5pt]l2.north east) {FILTERED};

\node[card, fill=softblue, below=of l2] (l3) {\textbf{Layer 3: Six-Shift Time Placebo}\\[1.5pt]Shifted signal matches $\sim$80\% of v3 gain ($+0.087$)};
\node[tag, fill=navy!18, text=navy] at ([xshift=-3.5pt,yshift=-3.5pt]l3.north east) {v3 PASS};

\node[card, fill=softteal, below=of l3] (l4) {\textbf{Layer 4: Off-Touch Queue (0--100\%)}\\[1.5pt]v3 $(1,2)$ CI hits 0 at 15\%; $(1,0)$ persists; v4 $+0.017$};
\node[tag, fill=teal!20, text=teal] at ([xshift=-3.5pt,yshift=-3.5pt]l4.north east) {SENSITIVE};

\draw[arr] (l1.south) -- (l2.north);
\draw[arr] (l2.south) -- (l3.north);
\draw[arr] (l3.south) -- (l4.north);
\end{tikzpicture}
\caption{Four-layer audit architecture. Passing a frozen test at Layer 2 does not guarantee timing-specific alpha under Layer 3 or queue robustness under Layer 4.}\label{fig:pipeline}
\end{figure}

Figure~\ref{fig:pipeline} summarises the sequence of controls. Each layer removes one alternative explanation for an apparent gain: unrealistic fills, trading less often, quoting differently regardless of signal timing, and an optimistic queue position.

\paragraph{Contributions.}
\begin{enumerate}
\item We show that a frozen four-asset test, passed under a zero-queue convention for off-touch quotes, loses most of its measured gain, and all of its excess over a placebo, when displayed depth is placed ahead.
\item We show that this sensitivity differs across assets: the excess over the placebo survives in the pooled results for 12 further assets.
\item We decompose fill markouts to describe how queueing changes the result.
\item We report the outcomes of the frozen tests that were run, including those that failed.
\end{enumerate}

\paragraph{Changes from earlier versions.} Earlier versions did not state that Model C assigns no queue ahead of off-touch quotes. One latency entry has been corrected from 99 to 98 USDT. The repository also carries a \texttt{protocol-v5} tag; no result from it is reported.

\section{Related Work}
\paragraph{Order flow and toxicity.} Short-horizon price changes are closely related to order-flow imbalance at the best quotes, with a smaller price impact when depth is larger~\cite{cont2014}. Volume-synchronised measures of flow toxicity have been proposed for the same purpose~\cite{easley2012}.

\paragraph{Market making and queues.} Inventory-based quoting follows the stochastic-control literature~\cite{avellaneda2008,cartea2015,cartea2018}. The value of queue position~\cite{moallemi2017} and queue-reactive order-book dynamics~\cite{huang2014} show that execution depends on the queue, not only on the quoted price.

\paragraph{Execution assumptions in backtests.} Permissive fill rules can diverge from live execution~\cite{delise2024}, and evaluation at the mid price omits execution costs~\cite{zhang2019}. Live experiments document a trade-off between fill probability and post-fill returns~\cite{albers2025}. Most closely related, Zhang et al.~\cite{zhang2026} show that a data-feed convention can reverse the backtest of a learned market maker, and Danait et al.~\cite{danait2026} examine what aggregate order books can identify about first-in, first-out execution. We focus on the queue assigned to off-touch quotes and on how it interacts with fill-matched baselines, placebo signals, and pre-specified tests.

\section{Data and Method}
\subsection{Data}
The data are five-level order-book snapshots and trade prints from Tardis.dev for Binance USDT-margined perpetuals; each sample day is one UTC day. Table~\ref{tab:data} lists the partitions. Protocols for the v3 and v4 tests were tagged in Git before their data were downloaded. The 12 v4 assets are LINK, LTC, BCH, AVAX, ADA, DOT, NEAR, ATOM, TRX, ETC, FIL, and UNI.

\begin{table}[t]
\centering
\caption{Dataset partitions. Brackets show days used to select quoting parameters.}\label{tab:data}
\footnotesize
\renewcommand{\arraystretch}{1.15}
\setlength{\tabcolsep}{1.5pt}
\begin{tabular}{@{}llcl@{}}
\toprule
\textbf{Partition} & \textbf{Assets} & \textbf{Days/asset} & \textbf{Period} \\
\midrule
Exploratory & BTC & 13 (8) & Oct 2025--Oct 2026 \\
Exploratory & ETH & 7 (4) & Apr 2026--Oct 2026 \\
Frozen v1 & BTC & 12 & Oct 2024--Sep 2025 \\
Frozen v1 & ETH & 12 & Apr 2025--Mar 2026 \\
Frozen v2 & BTC, ETH & 10 & Oct--Nov 2026 \\
Frozen v3 & SOL, BNB, XRP, DOGE & 23 & Jan 2025--Nov 2026 \\
Frozen v4 & 12 additional assets & 23 & Jan 2025--Nov 2026 \\
\bottomrule
\end{tabular}
\end{table}

\subsection{Signals and Quoting Rule}
The signal is the five-level depth imbalance, sampled every second; it is positive when more size rests on the bid side:
\[
\sigma_t = \frac{\sum_{i=1}^{5} q^{b}_{i,t} - \sum_{i=1}^{5} q^{a}_{i,t}}{\sum_{i=1}^{5} q^{b}_{i,t} + \sum_{i=1}^{5} q^{a}_{i,t}} \in [-1,1].
\]
With inventory skew $\kappa=2$ bps, signal skew $s$, widening $w$, and base half-spread $h_0$ (in bps), quotes are $r_t \mp h_t$:
\begin{align}
r_t &= m_{t-1}\left(1 - \kappa\frac{q_{t-1}}{q_{\max}}\cdot 10^{-4} + s\,\sigma_{t-1}\cdot 10^{-4}\right),\\
h_t &= m_{t-1}\,(h_0 + w\,|\sigma_{t-1}|)\cdot 10^{-4},
\end{align}
with $q_{\max}=10$ clips, zero fees in main tests, and mid-price mark-to-market. Clip sizes are $0.001$ base units (exploratory, v1, v2 BTC/ETH) or $100$ USDT notional (v3, v4, and cross-asset queue checks). Vanilla quoting is $s=w=0$.

Here $m$ is the mid price and $q$ the inventory. Equation (1) shifts both quotes against inventory and towards the signal; equation (2) sets the half-spread and widens it when the signal is strong. We write a rule as $(s,w)$. The selected rule is $(1,2)$; $(1,0)$ only skews and $(0,2)$ only widens.

\subsection{Fill and Queue Models}
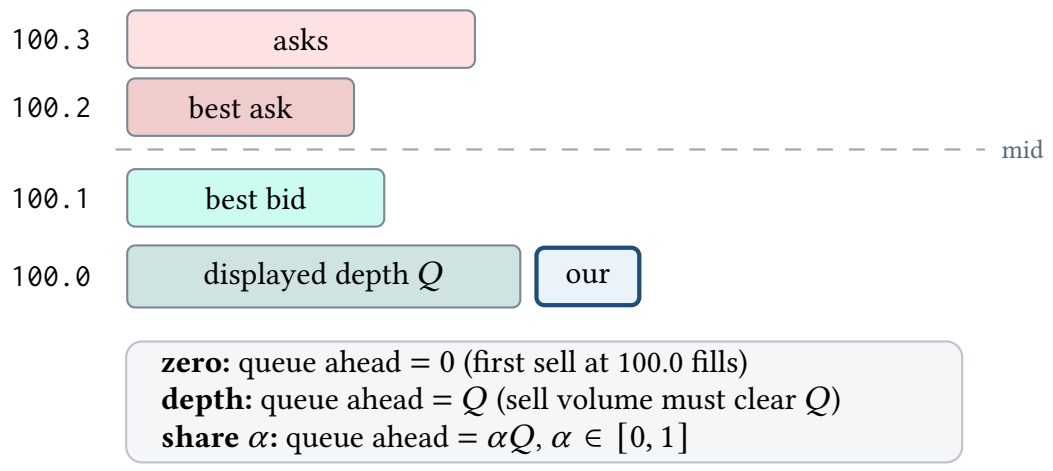
\begin{figure}[t]
\centering
\begin{tikzpicture}[font=\scriptsize, lvl/.style={draw=slate!80, rounded corners=1.5pt, minimum height=0.38cm, anchor=west}]
\draw[dashed, slate!60] (0.05,0.72) -- (5.8,0.72) node[right, font=\tiny, slate] {mid};
\node[anchor=east, font=\ttfamily\scriptsize] at (0,1.45) {100.3};
\node[lvl, fill=softred, minimum width=2.3cm] at (0.12,1.45) {asks};
\node[anchor=east, font=\ttfamily\scriptsize] at (0,1.00) {100.2};
\node[lvl, fill=crimson!22, minimum width=1.5cm] at (0.12,1.00) {best ask};

\node[anchor=east, font=\ttfamily\scriptsize] at (0,0.40) {100.1};
\node[lvl, fill=softteal, minimum width=1.7cm] at (0.12,0.40) {best bid};
\node[anchor=east, font=\ttfamily\scriptsize] at (0,-0.12) {100.0};
\node[lvl, fill=teal!20, minimum width=2.6cm] (d) at (0.12,-0.12) {displayed depth $Q$};
\node[draw=navy, thick, rounded corners=1.5pt, fill=softblue, minimum width=0.68cm, minimum height=0.38cm, anchor=west] (q) at (2.82,-0.12) {our};

\draw[rounded corners=3pt, fill=softgray, draw=slate!40] (0.12,-1.35) rectangle (5.65,-0.55);
\node[align=left, anchor=west, font=\scriptsize] at (0.24,-0.95) {%
  \textbf{zero:} queue ahead $=0$ (first sell at 100.0 fills)\\
  \textbf{depth:} queue ahead $=Q$ (sell volume must clear $Q$)\\
  \textbf{share $\alpha$:} queue ahead $=\alpha Q$, $\alpha\in[0,1]$
};
\end{tikzpicture}
\caption{Off-touch queue assumption on an illustrative book ladder. A bid below the best bid enters an existing level; the original simulator assumed zero orders ahead.}\label{fig:queue}
\end{figure}

\textbf{Model A} fills an order when a trade prints through it and permits quotes inside the spread. \textbf{Model B} restricts quotes to the tick grid and the touch and requires trade-through. \textbf{Model C} additionally tracks the queue at the touch, depleted by trades only, and assigns \emph{zero} queue to quotes placed behind the touch. We then vary that last assumption (Figure~\ref{fig:queue}). The \emph{depth} treatment places the displayed size ahead; \emph{through} also fills deeper quotes on trade-through. Cancellations are not modelled in any variant.

\subsection{Controls and Inference}
\textbf{Metric.} Gains are total PnL divided by filled notional, in bps per fill, relative to a baseline.
\textbf{Selection.} The grid $s\in\{0,1,2,4\}$, $w\in\{0,1,2\}$ was searched on selection days, and $(1,2)$ was then held fixed.
\textbf{Fill matching.} A vanilla quoter is randomly switched off each second until its fill count matches that of the rule. Without this control, a rule can appear better merely by trading less while every fill loses money.
\textbf{Placebo.} The signal is circularly shifted in time (six shifts). This preserves its distribution and persistence but breaks its alignment with returns. The difference \emph{real minus placebo} measures the part of a gain attributable to timing.
\textbf{Uncertainty.} We report 95\% bootstrap intervals: moving blocks of hourly PnL for the v1 and v3 asset tables, and resampling of whole days for the queue, v4, and placebo-decomposition results.

\section{Fill Realism and Frozen Tests}
\subsection{Fill models can reverse the sign}
\begin{figure}[t]
\centering
\begin{tikzpicture}
\begin{groupplot}[
  group style={group size=2 by 1, horizontal sep=0.6cm},
  width=0.52\columnwidth,
  height=4.3cm,
  ybar=1.5pt,
  symbolic x coords={A,B,C},
  xtick=data,
  tick label style={font=\scriptsize},
  label style={font=\scriptsize\bfseries},
  ymajorgrids=true,
  grid style={dashed, slate!25},
  enlarge x limits=0.28,
]
\nextgroupplot[
  bar width=5.5pt,
  title={BTC (USDT)},
  title style={font=\scriptsize\bfseries},
  ymin=-290, ymax=410,
  extra y ticks=0, extra y tick labels={}, extra y tick style={grid=major, grid style={slate!70, semithick}},
  legend style={font=\tiny, at={(1.08,1.22)}, anchor=south, legend columns=3, draw=none},
]
\addplot[fill=slate!55, draw=none] coordinates {(A,-227.3) (B,-224.4) (C,-225.1)};
\addplot[fill=navy, draw=none] coordinates {(A,341.3) (B,-191.6) (C,-190.5)};
\addplot[fill=amber, draw=none] coordinates {(A,310.8) (B,-175.3) (C,-174.4)};
\addlegendentry{vanilla}
\addlegendentry{$s{=}4,w{=}0$}
\addlegendentry{$s{=}4,w{=}1$}

\nextgroupplot[
  bar width=5.5pt,
  title={ETH (USDT)},
  title style={font=\scriptsize\bfseries},
  ymin=-8, ymax=8,
  extra y ticks=0, extra y tick labels={}, extra y tick style={grid=major, grid style={slate!70, semithick}},
]
\addplot[fill=slate!55, draw=none] coordinates {(A,-5.0) (B,-4.8) (C,-4.9)};
\addplot[fill=navy, draw=none] coordinates {(A,5.4) (B,-4.5) (C,-4.5)};
\addplot[fill=amber, draw=none] coordinates {(A,5.0) (B,-4.2) (C,-4.2)};
\end{groupplot}
\end{tikzpicture}
\caption{Held-out PnL across fill models A (naive), B (tick-aware), and C (queue-aware) at $h_0=1$ bp, fee 0.}\label{fig:fill}
\end{figure}
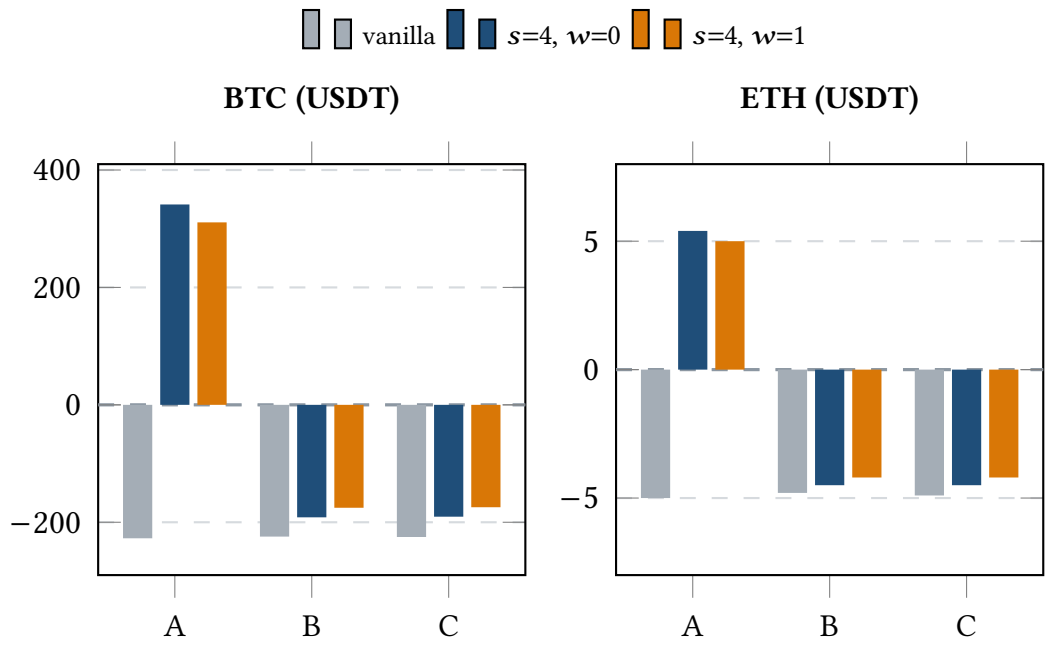

On five held-out BTC days, a skew-4 rule earns $+341.3$ USDT under Model A and loses $190.5$ USDT under Model C (Table~\ref{tab:fill}). Figure~\ref{fig:fill} shows that the reversal already occurs under Model B across both BTC and ETH, so it stems from restricting quotes to valid prices and trade-through fills rather than from touch-queue tracking. Across the v3 assets, Model A also produces $3.3$ to $4.7$ times as many fills as Model C.

\begin{table}[t]
\centering
\caption{Held-out exploratory PnL (USDT) by fill model ($h_0=1$ bp, fee 0).}\label{tab:fill}
\footnotesize
\renewcommand{\arraystretch}{1.12}
\setlength{\tabcolsep}{2.5pt}
\begin{tabular}{llrrrr}
\toprule
\textbf{Asset} & \textbf{Model} & \textbf{Vanilla} & \textbf{$s{=}4,w{=}0$} & \textbf{$s{=}4,w{=}1$} & \textbf{Sel.\ $(1,2)$} \\
\midrule
BTC & A naive & $-227.3$ & $+341.3$ & $+310.8$ & $-71.2$ \\
BTC & B tick-aware & $-224.4$ & $-191.6$ & $-175.3$ & $-72.2$ \\
BTC & C + queue & $-225.1$ & $-190.5$ & $-174.4$ & $-71.2$ \\
\midrule
ETH & A naive & $-5.0$ & $+5.4$ & $+5.0$ & $-1.5$ \\
ETH & B tick-aware & $-4.8$ & $-4.5$ & $-4.2$ & $-1.5$ \\
ETH & C + queue & $-4.9$ & $-4.5$ & $-4.2$ & $-1.5$ \\
\bottomrule
\end{tabular}
\end{table}

\subsection{Frozen tests}
The first two frozen tests, on BTC and ETH, required both assets to pass and were not confirmed (v2: $+0.004$ and $+0.075$ bps per fill; v1 details in Appendix~\ref{app:v1}). The v3 test on SOL, BNB, XRP, and DOGE passed (Table~\ref{tab:v3}): all four intervals lie above zero and the pooled gain is $+0.108$. Both the rule and its baseline still lose money; the gain is a smaller loss.

\begin{table}[t]
\centering
\caption{Frozen v3 (23 days/asset, Model C, $h_0=0$, fee 0).}\label{tab:v3}
\footnotesize
\renewcommand{\arraystretch}{1.12}
\setlength{\tabcolsep}{3pt}
\begin{tabular}{lrrl}
\toprule
\textbf{Asset} & \textbf{Chosen} & \textbf{Thinned} & \textbf{Diff [95\% CI]} \\
\midrule
SOL & $-1.068$ & $-1.126$ & $+0.058$ [$+0.044$, $+0.072$] \\
BNB & $-0.969$ & $-1.089$ & $+0.120$ [$+0.092$, $+0.148$] \\
XRP & $-0.890$ & $-1.017$ & $+0.127$ [$+0.112$, $+0.142$] \\
DOGE & $-0.966$ & $-1.100$ & $+0.134$ [$+0.116$, $+0.153$] \\
\midrule
\textbf{Pooled} & $\mathbf{-0.975}$ & $\mathbf{-1.082}$ & $\mathbf{+0.108}$ \textbf{[$+0.099$, $+0.116$]} \\
\bottomrule
\end{tabular}
\end{table}

\subsection{The placebo reproduces most of the gain}
\begin{figure}[t]
\centering
\begin{tikzpicture}
\begin{axis}[
  ybar=4pt,
  bar width=14pt,
  width=\columnwidth,
  height=4.4cm,
  symbolic x coords={both (1{,}2),skew (1{,}0),widen (0{,}2)},
  xtick=data,
  x tick label style={font=\scriptsize\bfseries},
  y tick label style={font=\scriptsize},
  ylabel={bps per fill},
  label style={font=\footnotesize\bfseries},
  ymin=-0.015, ymax=0.13,
  enlarge x limits=0.25,
  ymajorgrids=true,
  grid style={dashed, slate!25},
  extra y ticks=0, extra y tick labels={}, extra y tick style={grid=major, grid style={slate!70, semithick}},
  legend style={font=\scriptsize, at={(0.5,1.06)}, anchor=south, legend columns=2, draw=none},
]
\addplot[fill=navy, draw=none] coordinates {(both (1{,}2),0.108) (skew (1{,}0),0.028) (widen (0{,}2),0.108)};
\addplot[fill=slate!55, draw=none] coordinates {(both (1{,}2),0.087) (skew (1{,}0),0.000) (widen (0{,}2),0.098)};
\addlegendentry{Real signal}
\addlegendentry{6-shift placebo}
\end{axis}
\end{tikzpicture}
\caption{Pooled v3 attribution: widening drives most of the placebo gain; skew-only retains timing specificity.}\label{fig:split}
\end{figure}
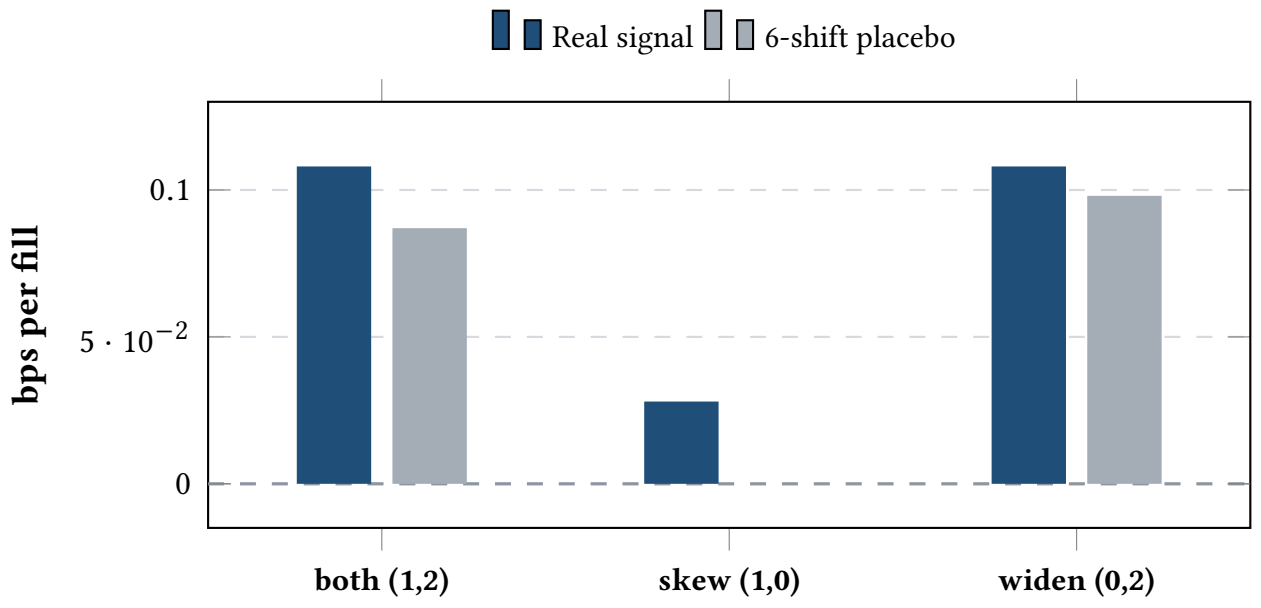

A gain over a fill-matched baseline need not come from timing. Table~\ref{tab:placebo} compares each asset with its placebo, and Table~\ref{tab:split} with Figure~\ref{fig:split} separates the two parts of the rule. Widening alone gains $+0.108$, but its placebo already gains $+0.098$: quoting farther away helps here largely regardless of when it is done. Skewing alone gains only $+0.028$, yet its placebo gains nothing, so this smaller effect depends on the timing of the signal.

\begin{table}[t]
\centering
\caption{Real vs.\ six-shift placebo differences (bps per fill). BTC and ETH use 35 days, including selection days; the v3 assets use 23.}\label{tab:placebo}
\footnotesize
\renewcommand{\arraystretch}{1.12}
\setlength{\tabcolsep}{2.5pt}
\begin{tabular}{lrrl}
\toprule
\textbf{Asset} & \textbf{Real} & \textbf{Placebo} & \textbf{Real $-$ placebo [95\% CI]} \\
\midrule
BTC & $+0.037$ & $+0.065$ & $-0.028$ [$-0.050$, $-0.009$] \\
ETH & $+0.065$ & $+0.089$ & $-0.024$ [$-0.037$, $-0.012$] \\
SOL & $+0.059$ & $+0.041$ & $+0.017$ [$+0.006$, $+0.030$] \\
BNB & $+0.121$ & $+0.113$ & $+0.008$ [$-0.013$, $+0.029$] \\
XRP & $+0.127$ & $+0.102$ & $+0.024$ [$+0.011$, $+0.040$] \\
DOGE & $+0.135$ & $+0.103$ & $+0.032$ [$+0.021$, $+0.044$] \\
\midrule
\textbf{v3 pooled} & $\mathbf{+0.108}$ & $\mathbf{+0.087}$ & $\mathbf{+0.021}$ \textbf{[$+0.012$, $+0.031$]} \\
\bottomrule
\end{tabular}
\end{table}

\begin{table}[t]
\centering
\caption{Pooled v3 decomposition (six shifts, day-cluster bootstrap).}\label{tab:split}
\footnotesize
\renewcommand{\arraystretch}{1.12}
\setlength{\tabcolsep}{2.5pt}
\begin{tabular}{lrrl}
\toprule
\textbf{Rule $(s,w)$} & \textbf{Real} & \textbf{Placebo} & \textbf{Real $-$ placebo [95\% CI]} \\
\midrule
$(1,2)$ both & $+0.108$ & $+0.087$ & $+0.021$ [$+0.013$, $+0.032$] \\
$(1,0)$ skew only & $+0.028$ & $0.000$ & $+0.028$ [$+0.024$, $+0.032$] \\
$(0,2)$ widen only & $+0.108$ & $+0.098$ & $+0.010$ [$+0.007$, $+0.015$] \\
\bottomrule
\end{tabular}
\end{table}

\paragraph{Tick size in v3.} As specified in its protocol, the frozen run detected each tick size on the first day. SOLUSDT's tick changed within the sample (mostly $0.01$ from December 2025, against $0.001$ initially), so later quotes used a finer grid than the market allowed. Using each day's tick gives $+0.080$ instead of $+0.058$ for SOL and a pooled $+0.114$ instead of $+0.108$. We keep $+0.108$ as the frozen result and treat the other values as a post-hoc sensitivity (\texttt{results/breakeven.txt}).

\section{Queue Position Behind the Touch}\label{sec:queue}
This section is post hoc and exploratory.

\subsection{Four assets: the advantage over the placebo disappears}
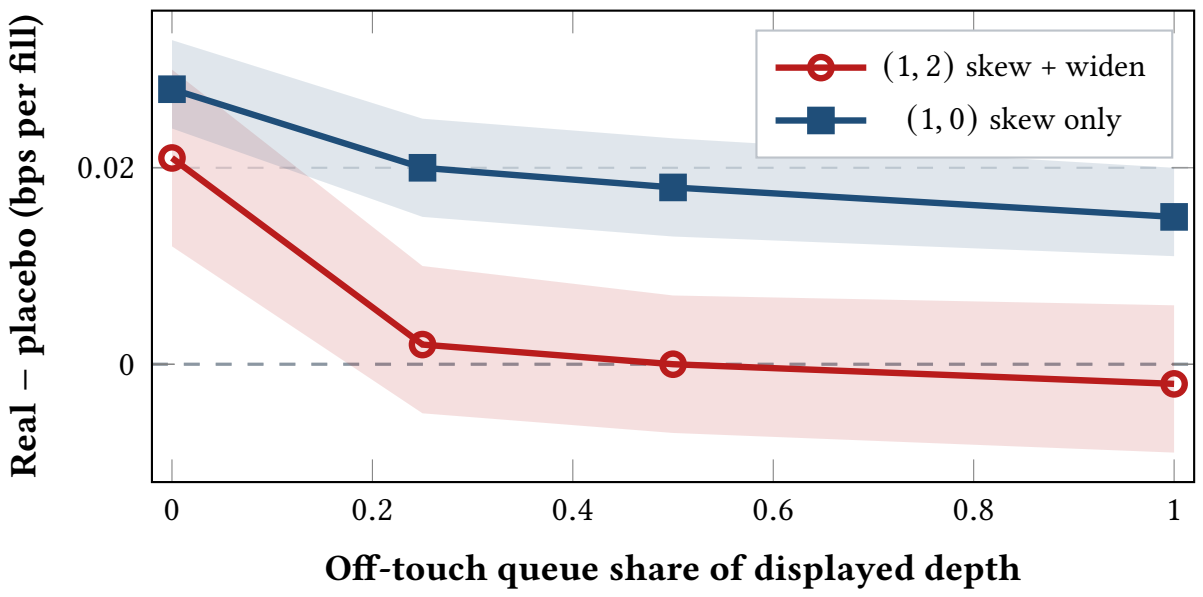
\begin{figure}[t]
\centering
\begin{tikzpicture}
\begin{axis}[
  width=\columnwidth,
  height=4.7cm,
  xlabel={Off-touch queue share of displayed depth},
  ylabel={Real $-$ placebo (bps per fill)},
  scaled y ticks=false,
  yticklabel style={/pgf/number format/fixed,/pgf/number format/precision=2},
  label style={font=\footnotesize\bfseries},
  tick label style={font=\scriptsize},
  xmin=-0.02, xmax=1.02,
  ymin=-0.012, ymax=0.036,
  ymajorgrids=true,
  grid style={dashed, slate!25},
  extra y ticks=0, extra y tick labels={}, extra y tick style={grid=major, grid style={slate!70, semithick}},
  legend style={font=\scriptsize, at={(0.98,0.96)}, anchor=north east, draw=slate!40},
]
\addplot[draw=none, name path=alo, forget plot] coordinates {(0,0.012) (0.25,-0.005) (0.5,-0.007) (1.0,-0.009)};
\addplot[draw=none, name path=ahi, forget plot] coordinates {(0,0.030) (0.25,0.010) (0.5,0.007) (1.0,0.006)};
\addplot[crimson, fill opacity=0.14, forget plot] fill between[of=alo and ahi];
\addplot[draw=none, name path=clo, forget plot] coordinates {(0,0.024) (0.25,0.015) (0.5,0.013) (1.0,0.011)};
\addplot[draw=none, name path=chi, forget plot] coordinates {(0,0.033) (0.25,0.025) (0.5,0.023) (1.0,0.020)};
\addplot[navy, fill opacity=0.14, forget plot] fill between[of=clo and chi];
\addplot[color=crimson, very thick, mark=o] coordinates {
  (0.0,0.021) (0.25,0.002) (0.50,0.000) (1.00,-0.002)
};
\addlegendentry{$(1,2)$ skew + widen}
\addplot[color=navy, very thick, mark=square*] coordinates {
  (0.0,0.028) (0.25,0.020) (0.50,0.018) (1.00,0.015)
};
\addlegendentry{$(1,0)$ skew only}
\end{axis}
\end{tikzpicture}
\caption{Signal-specific excess across queue shares on \texttt{v3\_pool}. Rule $(1,2)$ hits the CI-bound break-even threshold at $15\%$ (point estimate crosses zero between $25\%$ and $50\%$); $(1,0)$ remains positive to $100\%$. Shaded bands are 95\% intervals.}\label{fig:queue_curve}
\end{figure}

Table~\ref{tab:frac} and Figure~\ref{fig:queue_curve} vary the share of displayed depth placed ahead. For $(1,2)$, placing only a quarter of it ahead lowers the gain from $+0.108$ to $+0.047$, against $+0.044$ for the placebo. The skew-only rule loses part of its gain but stays above its placebo at every share. A finer sweep (Table~\ref{tab:breakeven}), which uses each day's tick, finds that the interval for $(1,2)$ first includes zero at a share of $0.15$.

\begin{table}[t]
\centering
\caption{Pooled v3 queue-share sweep ahead of off-touch quotes (bps per fill).}\label{tab:frac}
\footnotesize
\renewcommand{\arraystretch}{1.12}
\setlength{\tabcolsep}{2.2pt}
\begin{tabular}{llrrl}
\toprule
\textbf{Rule} & \textbf{Share} & \textbf{Real} & \textbf{Placebo} & \textbf{Real $-$ placebo} \\
\midrule
$(1,2)$ & 0\% & $+0.108$ & $+0.087$ & $+0.021$ [$+0.012$, $+0.030$] \\
 & 25\% & $+0.047$ & $+0.044$ & $+0.002$ [$-0.005$, $+0.010$] \\
 & 50\% & $+0.037$ & $+0.037$ & $0.000$ [$-0.007$, $+0.007$] \\
 & 100\% & $+0.029$ & $+0.031$ & $-0.002$ [$-0.009$, $+0.006$] \\
\midrule
$(1,0)$ & 0\% & $+0.028$ & $0.000$ & $+0.028$ [$+0.024$, $+0.033$] \\
 & 25\% & $+0.021$ & $+0.001$ & $+0.020$ [$+0.015$, $+0.025$] \\
 & 50\% & $+0.018$ & $0.000$ & $+0.018$ [$+0.013$, $+0.023$] \\
 & 100\% & $+0.015$ & $0.000$ & $+0.015$ [$+0.011$, $+0.020$] \\
\bottomrule
\end{tabular}
\end{table}

\begin{table}[t]
\centering
\caption{CI-bound break-even share where the $95\%$ CI of real minus placebo includes or falls below zero (\texttt{results/breakeven.txt}).}\label{tab:breakeven}
\footnotesize
\renewcommand{\arraystretch}{1.12}
\setlength{\tabcolsep}{4pt}
\begin{tabular}{lccc}
\toprule
\textbf{Pool} & \textbf{$(1,2)$} & \textbf{$(1,0)$} & \textbf{$(0,2)$} \\
\midrule
v3\_pool (4 assets) & 0.15 & none up to 1.0 & 0.15 \\
v4\_pool (12 assets) & none up to 1.0 & none up to 1.0 & none up to 1.0 \\
all\_pool (16 assets) & none up to 1.0 & none up to 1.0 & none up to 1.0 \\
\bottomrule
\end{tabular}
\end{table}

\subsection{Twelve further assets: the advantage persists in aggregate}
\begin{figure}[t]
\centering
\begin{tikzpicture}
\begin{axis}[width=0.98\columnwidth, height=9.2cm, symbolic y coords={BCH,FIL,TRX,ETC,AVAX,UNI,DOT,LINK,ADA,ATOM,LTC,NEAR,SOL*,DOGE*,BNB*,XRP*,v3 pooled,v4 pooled,all 16}, ytick={BCH,FIL,TRX,ETC,AVAX,UNI,DOT,LINK,ADA,ATOM,LTC,NEAR,SOL*,DOGE*,BNB*,XRP*,v3 pooled,v4 pooled,all 16}, y dir=reverse,
 tick label style={font=\scriptsize}, xlabel={Real $-$ placebo (bps per fill)}, label style={font=\footnotesize},
 scaled x ticks=false, x tick label style={/pgf/number format/fixed,/pgf/number format/precision=2},
 xmin=-0.05, xmax=0.115, xmajorgrids=true, grid style={dashed,slate!25}, extra x ticks={0}, extra x tick labels={}, extra x tick style={grid=major,grid style={slate!70}}]
\addplot+[only marks, mark=*, mark size=1.6pt, color=navy, error bars/.cd, x dir=both, x explicit] coordinates {(0.074,BCH) += (0.026,0) -= (0.027,0) (0.054,FIL) += (0.051,0) -= (0.042,0) (0.046,TRX) += (0.032,0) -= (0.035,0) (0.036,ETC) += (0.025,0) -= (0.020,0) (0.029,AVAX) += (0.022,0) -= (0.022,0) (0.009,UNI) += (0.023,0) -= (0.018,0) (0.008,DOT) += (0.033,0) -= (0.026,0) (0.007,LINK) += (0.015,0) -= (0.014,0) (-0.004,ADA) += (0.027,0) -= (0.023,0) (-0.007,ATOM) += (0.033,0) -= (0.030,0) (-0.016,LTC) += (0.024,0) -= (0.026,0) (-0.017,NEAR) += (0.032,0) -= (0.021,0) (0.010,SOL*) += (0.013,0) -= (0.013,0) (0.000,DOGE*) += (0.012,0) -= (0.014,0) (-0.009,BNB*) += (0.022,0) -= (0.020,0) (-0.013,XRP*) += (0.011,0) -= (0.009,0)};
\addplot+[only marks, mark=diamond*, mark size=2.8pt, color=crimson, error bars/.cd, x dir=both, x explicit] coordinates {(-0.004,v3 pooled) += (0.008,0) -= (0.007,0) (0.017,v4 pooled) += (0.009,0) -= (0.008,0) (0.009,all 16) += (0.007,0) -= (0.006,0)};
\end{axis}
\end{tikzpicture}
\caption{Timing-specific gain of rule $(1,2)$ for each of 16 assets with full displayed depth off-touch (95\% intervals; \texttt{results/breakeven.txt}). Asterisks mark the four v3 assets; diamonds are pooled estimates. An interval entirely to the right of zero means that the real signal beats its time-shifted placebo.}\label{fig:forest}
\end{figure}
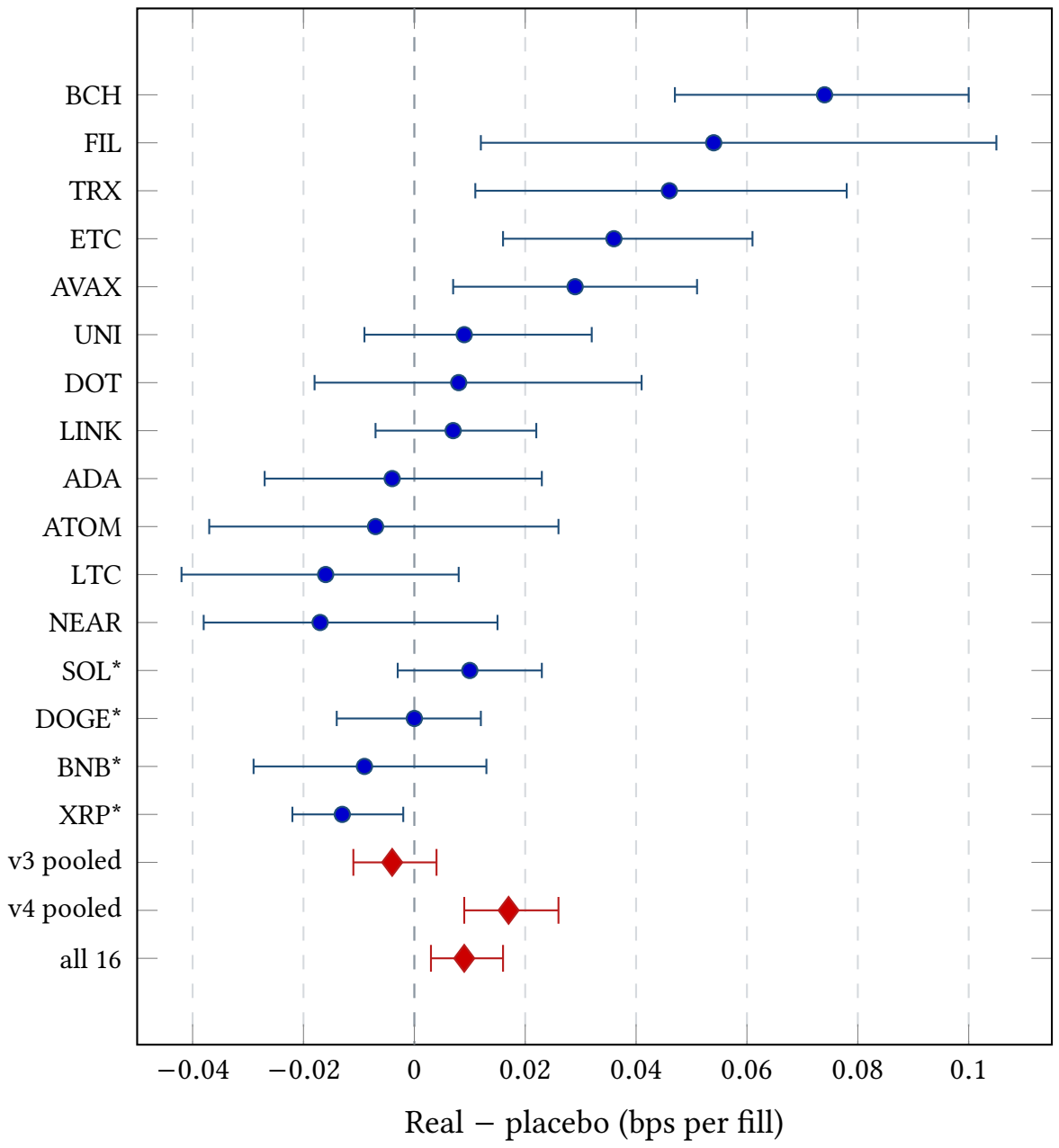

The same sweep on the v4 assets gives a different picture (Table~\ref{tab:wide}). At full depth $(1,2)$ gains $+0.031$ against $+0.014$ for its placebo, a difference of $+0.017$. Figure~\ref{fig:forest} shows that this average hides wide variation: the individual interval lies above zero for BCH, FIL, TRX, ETC, and AVAX only; none of the four v3 assets shows a positive difference whose interval excludes zero, and XRP's is negative (with SOL's first-day tick instead, its interval lies just above zero; Table~\ref{tab:qa}). The four-asset conclusion therefore should not be extrapolated, and neither should the twelve-asset average.

\begin{table*}[t]
\centering
\caption{Queue-share sweep on the 12 v4 assets, and the excess over placebo on all 16 assets (bps per fill, exploratory; \texttt{results/breakeven.txt}).}\label{tab:wide}
\footnotesize
\begin{tabular}{llrrll}
\toprule
\textbf{Rule} & \textbf{Share} & \textbf{Real (12)} & \textbf{Placebo (12)} & \textbf{Real $-$ placebo (12)} & \textbf{Real $-$ placebo (16)} \\
\midrule
$(1,2)$ & 0\% & $+0.151$ & $+0.103$ & $+0.047$ [$+0.038$, $+0.057$] & $+0.038$ [$+0.031$, $+0.046$] \\
 & 25\% & $+0.067$ & $+0.042$ & $+0.025$ [$+0.016$, $+0.035$] & $+0.017$ [$+0.009$, $+0.025$] \\
 & 50\% & $+0.048$ & $+0.028$ & $+0.019$ [$+0.010$, $+0.029$] & $+0.012$ [$+0.005$, $+0.019$] \\
 & 100\% & $+0.031$ & $+0.014$ & $+0.017$ [$+0.009$, $+0.026$] & $+0.009$ [$+0.003$, $+0.016$] \\
\midrule
$(1,0)$ & 0\% & $+0.036$ & $-0.001$ & $+0.038$ [$+0.032$, $+0.044$] & $+0.034$ [$+0.030$, $+0.039$] \\
 & 25\% & $+0.026$ & $-0.001$ & $+0.027$ [$+0.022$, $+0.032$] & $+0.025$ [$+0.020$, $+0.029$] \\
 & 50\% & $+0.022$ & $-0.001$ & $+0.024$ [$+0.019$, $+0.029$] & $+0.021$ [$+0.017$, $+0.026$] \\
 & 100\% & $+0.018$ & $-0.002$ & $+0.020$ [$+0.015$, $+0.026$] & $+0.018$ [$+0.014$, $+0.022$] \\
\bottomrule
\end{tabular}
\end{table*}

\subsection{Where the gain comes from}\label{sec:mech}
We split each fill's markout into the \emph{quoted edge} (mid price at decision time minus fill price, signed by side) and the subsequent \emph{move} of the mid over five seconds. Table~\ref{tab:mech} reports each term for the rule relative to its thinned baseline, less the same quantity for the placebo. From zero to full depth, the quoted edge changes little or moderately, while the move becomes clearly more adverse. Our interpretation is that a queued order is filled only after more volume has traded at its price, and such occasions tend to precede larger unfavourable moves. This is a description of simulated fills, not evidence about live queue behaviour.

\begin{table}[t]
\centering
\caption{Real minus placebo decomposition, 5\,s horizon (bps per fill, exploratory; \texttt{results/decomp.txt}). These are fill markouts, not the end-of-day PnL per fill used elsewhere.}\label{tab:mech}
\footnotesize
\setlength{\tabcolsep}{2.5pt}
\begin{tabular}{lllrrl}
\toprule
\textbf{Assets} & \textbf{Rule} & \textbf{Share} & \textbf{Quoted} & \textbf{Move} & \textbf{Markout [95\% CI]} \\
\midrule
v3 (4) & $(1,2)$ & 0\% & $+0.058$ & $-0.036$ & $+0.022$ [$+0.016$, $+0.028$] \\
 & & 100\% & $+0.057$ & $-0.058$ & $-0.001$ [$-0.007$, $+0.005$] \\
 & $(1,0)$ & 0\% & $+0.058$ & $-0.031$ & $+0.027$ [$+0.023$, $+0.031$] \\
 & & 100\% & $+0.059$ & $-0.045$ & $+0.014$ [$+0.010$, $+0.019$] \\
\midrule
v4 (12) & $(1,2)$ & 0\% & $+0.049$ & $-0.007$ & $+0.043$ [$+0.037$, $+0.048$] \\
 & & 100\% & $+0.039$ & $-0.029$ & $+0.011$ [$+0.005$, $+0.016$] \\
 & $(1,0)$ & 0\% & $+0.045$ & $-0.012$ & $+0.033$ [$+0.029$, $+0.037$] \\
 & & 100\% & $+0.039$ & $-0.023$ & $+0.016$ [$+0.012$, $+0.020$] \\
\bottomrule
\end{tabular}
\end{table}

\subsection{A tick-size explanation was not confirmed}\label{sec:v4}
\begin{figure*}[t]
\centering
\begin{tikzpicture}
\begin{axis}[ybar=1pt, bar width=7pt, width=0.95\textwidth, height=4.4cm, symbolic x coords={BCH,TRX,AVAX,LINK,ETC,LTC,UNI,ADA,DOT,ATOM,NEAR,FIL}, xtick=data,
 tick label style={font=\scriptsize}, ylabel={Gain (bps per fill)}, label style={font=\footnotesize}, ymin=-0.05, ymax=0.22,
 scaled y ticks=false, y tick label style={/pgf/number format/fixed,/pgf/number format/precision=2},
 ymajorgrids=true, grid style={dashed,slate!25}, extra y ticks={0}, extra y tick labels={}, extra y tick style={grid=major,grid style={slate!70}},
 legend style={font=\scriptsize, at={(0.5,1.03)}, anchor=south, legend columns=2, draw=none}]
\addplot[fill=navy, draw=none] coordinates {(BCH,0.181) (TRX,0.173) (AVAX,0.169) (LINK,0.135) (ETC,0.194) (LTC,0.099) (UNI,0.146) (ADA,0.133) (DOT,0.148) (ATOM,0.110) (NEAR,0.147) (FIL,0.154)};
\addplot[fill=amber, draw=none] coordinates {(BCH,0.128) (TRX,0.103) (AVAX,0.040) (LINK,0.011) (ETC,0.065) (LTC,-0.029) (UNI,0.012) (ADA,0.003) (DOT,0.002) (ATOM,-0.007) (NEAR,-0.012) (FIL,0.058)};
\legend{Zero queue, Full displayed depth}
\end{axis}
\end{tikzpicture}
\caption{Gain of rule $(1,2)$ over its thinned baseline on the 12 v4 assets, ordered by relative tick size. Adding the queue lowers the gain on every asset, by different amounts (values in Table~\ref{tab:v4}).}\label{fig:v4bars}
\end{figure*}
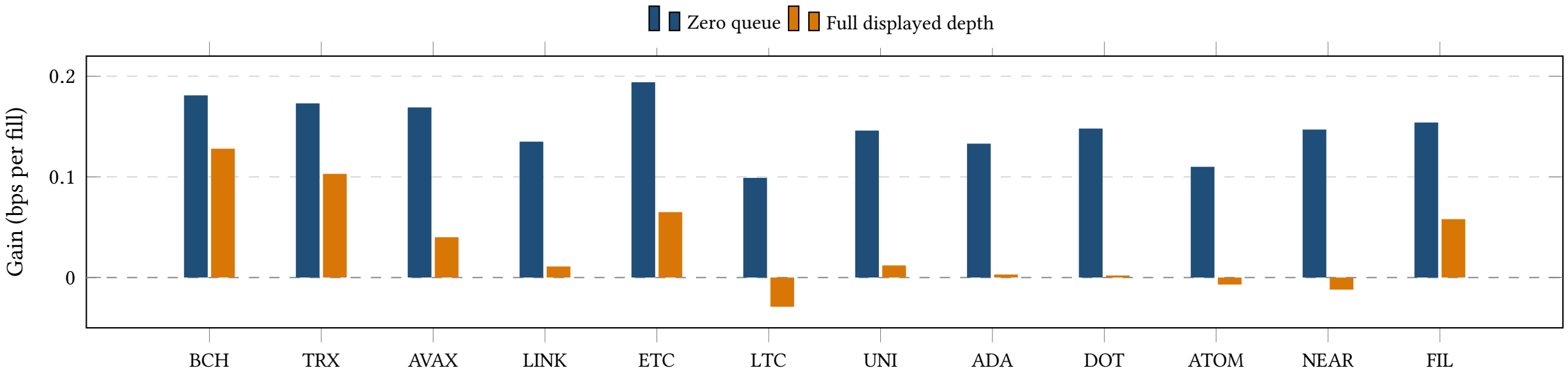

\texttt{protocol-v4} predicted that $D$, the gain under the zero queue minus the gain under the depth queue, rises with relative tick size. It did not meet the pre-specified criterion (Spearman $\rho=0.448$, one-sided $p=0.074$; Figure~\ref{fig:v4bars}). $D$ is positive for all 12 assets, but this is partly expected by construction, since adding a queue removes fills that widening relies on. \texttt{DEVIATIONS-v4.md} records a change to tick detection made after the protocol was frozen and before results were seen.

\subsection{A learned quoter}\label{sec:v6}
Table~\ref{tab:v6} summarises the learned-quoter test.

\begin{table}[t]
\centering
\caption{The v6 learned quoter on 11 test days: gain over thinned vanilla (bps per fill; \texttt{results/ml\_v6.txt}).}\label{tab:v6}
\footnotesize
\begin{tabular}{lll}
\toprule
\textbf{Quantity} & \textbf{Estimate [95\% CI]} & \textbf{Status} \\
\midrule
D $-$ Z, full depth & $+0.011$ [$-0.153$, $+0.258$] & primary, failed \\
Z, training simulator & $+1.311$ & secondary \\
Z, full depth & $+0.061$ [$-0.404$, $+0.379$] & secondary \\
D, full depth & $+0.072$ [$-0.156$, $+0.241$] & secondary \\
Rule $(1,2)$, full depth & $+0.034$ [$+0.024$, $+0.041$] & reference \\
\bottomrule
\end{tabular}
\end{table}

\texttt{protocol-v6} was tagged before any policy was trained, on data already analysed with fixed rules. A small neural quoter was trained on 2025 days with a zero queue (arm Z) or full depth (arm D) and evaluated with full depth on 11 days in 2026. The primary hypothesis, that D outperforms Z, failed: $+0.011$ $[-0.153,+0.258]$ bps per fill. Descriptively, Z gains $+1.311$ in its training simulator and $+0.061$ $[-0.404,+0.379]$ with full depth. Neither arm is distinguishable from zero at full depth, whereas the fixed rule $(1,2)$ gains $+0.034$ $[+0.024,+0.041]$ on the same days. With so few test days, the failure does not establish the absence of an effect.

\section{Discussion}
\paragraph{Implications for backtesting.} The choice of queue model behaves like an influential hyperparameter that is rarely reported. We suggest that studies (i) state the queue assumption at every quoted price, including behind the touch; (ii) sweep it rather than fix it; (iii) match baselines on fill count; (iv) compare with a placebo signal; and (v) decompose composite rules. Pre-specification remains valuable, but it complements these checks and does not replace them.

\paragraph{Economic significance.} The effects are small relative to losses: in 35-day Model C runs on BTC and ETH, the selected rule needs a maker rebate of about $0.9$--$1.0$ bps at $h_0=0$ ($0.8$--$0.9$ at $h_0=1$) to break even, holding fills fixed. Latency worsens the results (Appendix~\ref{app:lat}).

\paragraph{Limitations.} Snapshots omit cancellations and market impact, so the true queue position is unknown and our treatments are scenarios rather than estimates. Sample days are mostly the first day of each month and all data come from one venue. The queue sweep, per-asset results, and decomposition are post hoc and unadjusted for multiple comparisons. The v1 thinning rate was calibrated on selection days. No rule is profitable at zero fee on the six originally studied assets.

\section{Conclusion}
A frozen test established that a rule beat a fill-matched baseline inside a particular simulator. It did not establish that the advantage would survive a different, equally defensible treatment of queue position, and on four assets it did not survive relative to a placebo. On twelve others a smaller advantage remained in aggregate. Queue assumptions should therefore be reported and stress-tested with the same care as the statistical protocol. Order-level data or live experiments are needed to determine which treatment is closest to reality.

\section*{Reproducibility}
Code, protocols, and outputs are available at \url{https://github.com/sisodiyaanand/mm-backtest-audit} (tags \texttt{protocol-v1}--\texttt{protocol-v6}); key outputs are \texttt{results/breakeven.txt}, \texttt{results/decomp.txt}, \texttt{results/ml\_v6.txt}, and \texttt{results/check\_all.txt}. Tardis.dev data are not redistributed.

\section*{Disclosure of AI Assistance}
Generative AI tools were used strictly for minor LaTeX formatting and light language polishing. The research design, protocol pre-specification, simulator implementation, experiments, statistical audits, and interpretation of results were carried out independently by the author, who takes full responsibility for the final manuscript.

\FloatBarrier
\appendix
\section{Signal Diagnostics}
Depth imbalance has an out-of-sample Spearman information coefficient of $0.22$--$0.44$ on BTC (Table~\ref{tab:ablation}); adding five-level order-flow imbalance does not improve it (lower or tied in 13 of 14 cases). The most toxic signal quintile has a worse 5\,s maker markout than the safest on six of seven days.

\begin{table}[t]
\centering
\caption{Purged walk-forward Spearman IC (5 folds, BTC 1s bars).}\label{tab:ablation}
\footnotesize
\renewcommand{\arraystretch}{1.12}
\setlength{\tabcolsep}{3.5pt}
\begin{tabular}{lcccc}
\toprule
\textbf{Day} & \textbf{1s base} & \textbf{1s +OFI} & \textbf{5s base} & \textbf{5s +OFI} \\
\midrule
2026-04-01 & 0.436 & 0.434 & 0.293 & 0.292 \\
2026-05-01 & 0.392 & 0.391 & 0.328 & 0.328 \\
2026-06-01 & 0.388 & 0.385 & 0.314 & 0.313 \\
2026-07-01 & 0.322 & 0.324 & 0.219 & 0.219 \\
2026-08-01 & 0.239 & 0.233 & 0.329 & 0.326 \\
2026-09-01 & 0.351 & 0.346 & 0.291 & 0.289 \\
2026-10-01 & 0.377 & 0.374 & 0.315 & 0.313 \\
\bottomrule
\end{tabular}
\end{table}

\section{First Frozen Test and Exploratory Controls}\label{app:v1}
On exploratory BTC days, $(1,2)$ beat a thinned vanilla quoter by $+21.5$ USDT (Table~\ref{tab:thin}); a 20-seed rerun matched on test days gave $+10.7$. The first frozen test failed because the ETH interval included zero (Table~\ref{tab:conf}). Table~\ref{tab:perfill} is a post-hoc per-fill view.

\begin{table}[t]
\centering
\caption{Exploratory held-out days (Model C, fee 0): chosen minus thinned vanilla.}\label{tab:thin}
\footnotesize
\renewcommand{\arraystretch}{1.12}
\setlength{\tabcolsep}{2.2pt}
\begin{tabular}{llrrrl}
\toprule
\textbf{Asset} & \textbf{$h_0$} & \textbf{Vanilla} & \textbf{Chosen} & \textbf{Thinned} & \textbf{Diff [95\% CI]} \\
\midrule
BTC & 0 bp & $-638.8$ & $-235.5$ & $-257.0$ & $+21.5$ [$+1.1$, $+41.6$] \\
BTC & 0.5 bp & $-448.3$ & $-131.3$ & $-153.3$ & $+22.0$ [$+7.8$, $+36.2$] \\
BTC & 1 bp & $-225.1$ & $-71.2$ & $-80.9$ & $+9.8$ [$-0.8$, $+20.4$] \\
ETH & 0 bp & $-13.5$ & $-4.8$ & $-6.1$ & $+1.3$ [$+0.5$, $+2.0$] \\
ETH & 0.5 bp & $-9.7$ & $-2.7$ & $-3.7$ & $+1.0$ [$+0.5$, $+1.4$] \\
ETH & 1 bp & $-4.9$ & $-1.5$ & $-1.7$ & $+0.3$ [$-0.0$, $+0.5$] \\
\bottomrule
\end{tabular}
\end{table}

\begin{table}[t]
\centering
\caption{Frozen v1 (12 unseen days/asset, Model C, $h_0=0$, 20-seed thinned average, fee 0).}\label{tab:conf}
\footnotesize
\renewcommand{\arraystretch}{1.12}
\setlength{\tabcolsep}{4pt}
\begin{tabular}{llrr}
\toprule
\textbf{Asset} & \textbf{Quoter} & \textbf{Fills} & \textbf{PnL (USDT)} \\
\midrule
BTC & vanilla & 244\,761 & $-2104.6$ \\
BTC & chosen & 83\,000 & $-669.4$ \\
BTC & vanilla thinned & 96\,372 & $-845.7$ \\
\multicolumn{4}{l}{\quad \emph{Diff.: $+176.3$, 95\% CI $[+133.3,+216.8]$}} \\
\midrule
ETH & vanilla & 430\,630 & $-114.9$ \\
ETH & chosen & 201\,406 & $-50.4$ \\
ETH & vanilla thinned & 193\,804 & $-51.9$ \\
\multicolumn{4}{l}{\quad \emph{Diff.: $+1.6$, 95\% CI $[-1.7,+4.5]$}} \\
\bottomrule
\end{tabular}
\end{table}

\begin{table}[t]
\centering
\caption{Post-hoc v1 bps per fill vs.\ baselines.}\label{tab:perfill}
\footnotesize
\renewcommand{\arraystretch}{1.12}
\setlength{\tabcolsep}{2.2pt}
\begin{tabular}{llrrl}
\toprule
\textbf{Asset} & \textbf{Baseline} & \textbf{Chosen} & \textbf{Base} & \textbf{Diff [95\% CI]} \\
\midrule
BTC & vanilla & $-0.962$ & $-1.001$ & $+0.039$ [$+0.012$, $+0.066$] \\
BTC & thinned (train) & $-0.962$ & $-1.024$ & $+0.063$ [$+0.029$, $+0.098$] \\
BTC & thinned (matched) & $-0.962$ & $-1.019$ & $+0.058$ [$+0.022$, $+0.096$] \\
ETH & vanilla & $-0.947$ & $-0.989$ & $+0.042$ [$+0.014$, $+0.067$] \\
ETH & thinned (train) & $-0.947$ & $-0.995$ & $+0.048$ [$+0.015$, $+0.079$] \\
ETH & thinned (matched) & $-0.947$ & $-1.004$ & $+0.057$ [$+0.024$, $+0.087$] \\
\bottomrule
\end{tabular}
\end{table}

\section{Queue Variants by Asset}
Tables~\ref{tab:q} and~\ref{tab:qa} report the depth and through treatments, pooled and by asset.

\begin{table}[t]
\centering
\caption{Pooled v3 off-touch queue treatments (bps per fill).}\label{tab:q}
\footnotesize
\renewcommand{\arraystretch}{1.12}
\setlength{\tabcolsep}{2.2pt}
\begin{tabular}{llrrl}
\toprule
\textbf{Rule} & \textbf{Queue} & \textbf{Real} & \textbf{Placebo} & \textbf{Real $-$ placebo} \\
\midrule
$(1,2)$ & zero & $+0.108$ & $+0.087$ & $+0.021$ [$+0.012$, $+0.030$] \\
 & depth & $+0.029$ & $+0.031$ & $-0.002$ [$-0.009$, $+0.006$] \\
 & through & $+0.026$ & $+0.028$ & $-0.002$ [$-0.010$, $+0.006$] \\
\midrule
$(1,0)$ & zero & $+0.028$ & $0.000$ & $+0.028$ [$+0.024$, $+0.033$] \\
 & depth & $+0.015$ & $+0.000$ & $+0.015$ [$+0.011$, $+0.020$] \\
 & through & $+0.013$ & $0.000$ & $+0.013$ [$+0.009$, $+0.018$] \\
\midrule
$(0,2)$ & zero & $+0.108$ & $+0.098$ & $+0.010$ [$+0.006$, $+0.015$] \\
 & depth & $+0.035$ & $+0.035$ & $0.000$ [$-0.004$, $+0.004$] \\
 & through & $+0.031$ & $+0.031$ & $0.000$ [$-0.004$, $+0.004$] \\
\bottomrule
\end{tabular}
\end{table}

\begin{table}[t]
\centering
\caption{Rule $(1,2)$ per-asset off-touch depth comparison (100 USDT notional). Tick is relative tick size in bps of price.}\label{tab:qa}
\footnotesize
\renewcommand{\arraystretch}{1.12}
\setlength{\tabcolsep}{2.2pt}
\begin{tabular}{lrrrl}
\toprule
\textbf{Asset} & \textbf{Tick} & \textbf{Zero} & \textbf{Depth} & \textbf{Depth real $-$ placebo} \\
\midrule
BTC & 0.012 & $+0.043$ & $+0.040$ & $-0.023$ [$-0.046$, $-0.003$] \\
ETH & 0.046 & $+0.060$ & $+0.055$ & $-0.025$ [$-0.040$, $-0.011$] \\
SOL & 0.075 & $+0.058$ & $+0.046$ & $+0.013$ [$+0.003$, $+0.025$] \\
BNB & 0.139 & $+0.119$ & $+0.080$ & $-0.009$ [$-0.029$, $+0.013$] \\
XRP & 0.519 & $+0.128$ & $+0.004$ & $-0.013$ [$-0.022$, $-0.002$] \\
DOGE & 0.651 & $+0.133$ & $+0.009$ & $0.000$ [$-0.014$, $+0.012$] \\
\bottomrule
\end{tabular}
\end{table}

\begin{table}[t]
\centering
\caption{Frozen v4 (23 days/asset, rule $(1,2)$, ordered by relative tick size in bps of price).}\label{tab:v4}
\footnotesize
\renewcommand{\arraystretch}{1.12}
\setlength{\tabcolsep}{1.8pt}
\begin{tabular}{lrrrrl}
\toprule
\textbf{Asset} & \textbf{Tick} & \textbf{Zero} & \textbf{Depth} & \textbf{$D$} & \textbf{Depth real $-$ placebo} \\
\midrule
BCH & 0.267 & $+0.181$ & $+0.128$ & $+0.053$ & $+0.074$ [$+0.047$, $+0.100$] \\
TRX & 0.343 & $+0.173$ & $+0.103$ & $+0.070$ & $+0.046$ [$+0.011$, $+0.078$] \\
AVAX & 0.796 & $+0.169$ & $+0.040$ & $+0.128$ & $+0.029$ [$+0.007$, $+0.051$] \\
LINK & 0.812 & $+0.135$ & $+0.011$ & $+0.124$ & $+0.007$ [$-0.007$, $+0.022$] \\
ETC & 0.876 & $+0.194$ & $+0.065$ & $+0.129$ & $+0.036$ [$+0.016$, $+0.061$] \\
LTC & 1.420 & $+0.099$ & $-0.029$ & $+0.128$ & $-0.016$ [$-0.042$, $+0.008$] \\
UNI & 1.867 & $+0.146$ & $+0.012$ & $+0.134$ & $+0.009$ [$-0.009$, $+0.032$] \\
ADA & 2.913 & $+0.133$ & $+0.003$ & $+0.130$ & $-0.004$ [$-0.027$, $+0.023$] \\
DOT & 3.914 & $+0.148$ & $+0.002$ & $+0.146$ & $+0.008$ [$-0.018$, $+0.041$] \\
ATOM & 4.157 & $+0.110$ & $-0.007$ & $+0.116$ & $-0.007$ [$-0.037$, $+0.026$] \\
NEAR & 4.841 & $+0.147$ & $-0.012$ & $+0.158$ & $-0.017$ [$-0.038$, $+0.015$] \\
FIL & 5.492 & $+0.154$ & $+0.058$ & $+0.095$ & $+0.054$ [$+0.012$, $+0.105$] \\
\bottomrule
\end{tabular}
\end{table}

\section{Latency}\label{app:lat}
\begin{figure}[t]
\centering
\begin{tikzpicture}
\begin{axis}[
  width=\columnwidth,
  height=4.4cm,
  xlabel={Extra delay (ms)},
  ylabel={Total PnL (USDT)},
  label style={font=\footnotesize\bfseries},
  tick label style={font=\scriptsize},
  ymajorgrids=true,
  grid style={dashed, slate!25},
  extra y ticks=0, extra y tick labels={}, extra y tick style={grid=major, grid style={slate!70, semithick}},
  legend style={font=\scriptsize, at={(0.98,0.96)}, anchor=north east, draw=slate!40},
]
\addplot[thick, color=navy, mark=o] coordinates {(0,625) (100,405) (200,243) (500,-141) (1000,-587) (2000,-1132)};
\addlegendentry{$s{=}4,w{=}1$}
\addplot[thick, color=amber, mark=square*] coordinates {(0,412) (100,232) (200,98) (500,-215) (1000,-578) (2000,-1029)};
\addlegendentry{$s{=}4,w{=}2$}
\addplot[thick, dashed, color=slate, mark=triangle*] coordinates {(0,-149) (100,-292) (200,-407) (500,-663) (1000,-939) (2000,-1197)};
\addlegendentry{Vanilla}
\end{axis}
\end{tikzpicture}
\caption{Model A BTC latency decay across four days. Both skewed rules cross zero between 200 and 500\,ms.}\label{fig:latency_cliff}
\end{figure}
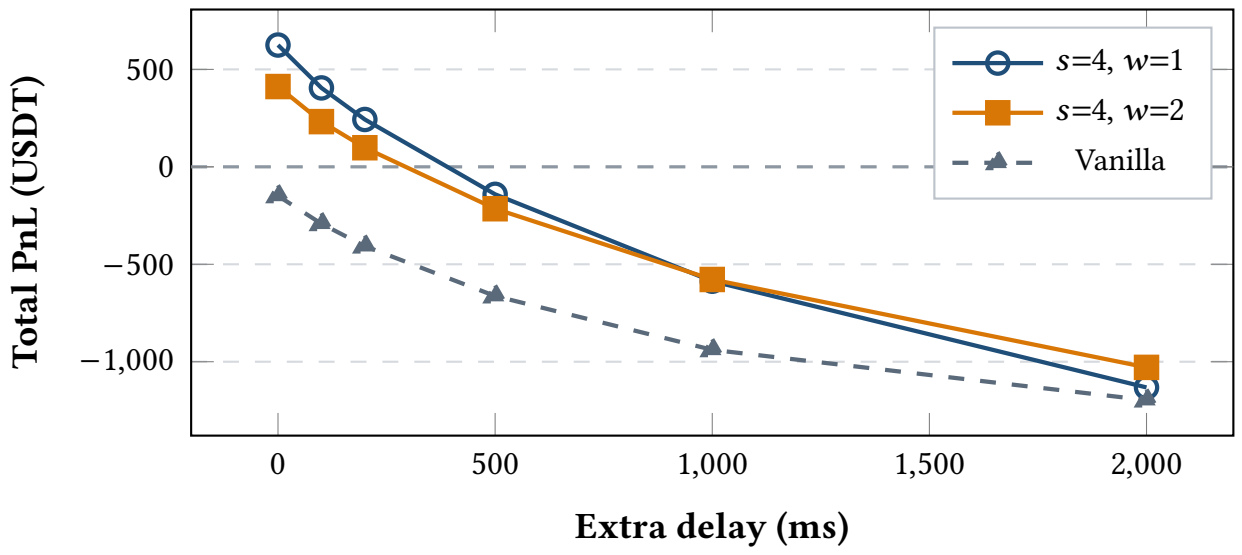

Tables~\ref{tab:latc} and~\ref{tab:lat} and Figure~\ref{fig:latency_cliff} show that added delay worsens results. Under the optimistic Model A, the skew-4 profit turns negative between 200 and 500\,ms.

\begin{table}[t]
\centering
\caption{Model C total PnL (USDT, $h_0=0$, fee 0) by extra quote lag.}\label{tab:latc}
\footnotesize
\renewcommand{\arraystretch}{1.12}
\setlength{\tabcolsep}{4pt}
\begin{tabular}{llrrr}
\toprule
\textbf{Asset} & \textbf{Quoter} & \textbf{0 s} & \textbf{1 s} & \textbf{2 s} \\
\midrule
BTC & vanilla & $-5322.6$ & $-8017.8$ & $-10076.1$ \\
BTC & chosen & $-1864.1$ & $-3669.4$ & $-5301.0$ \\
ETH & vanilla & $-256.5$ & $-395.9$ & $-500.0$ \\
ETH & chosen & $-104.9$ & $-206.7$ & $-294.8$ \\
\bottomrule
\end{tabular}
\end{table}

\begin{table}[t]
\centering
\caption{Model A total PnL (USDT), four BTC days, 100 ms bars.}\label{tab:lat}
\footnotesize
\renewcommand{\arraystretch}{1.12}
\setlength{\tabcolsep}{2.5pt}
\begin{tabular}{lrrrrrr}
\toprule
\textbf{Rule} & \textbf{0 ms} & \textbf{100 ms} & \textbf{200 ms} & \textbf{500 ms} & \textbf{1 s} & \textbf{2 s} \\
\midrule
Vanilla & $-149$ & $-292$ & $-407$ & $-663$ & $-939$ & $-1197$ \\
$s{=}4,w{=}1$ & $+625$ & $+405$ & $+243$ & $-141$ & $-587$ & $-1132$ \\
$s{=}4,w{=}2$ & $+412$ & $+232$ & $+98$ & $-215$ & $-578$ & $-1029$ \\
\bottomrule
\end{tabular}
\end{table}

\FloatBarrier

\end{document}